\documentclass[11pt]{article}
\usepackage[margin=1in]{geometry}
\usepackage{amsmath,amssymb,amsthm}
\usepackage{hyperref}

\newtheorem{theorem}{Theorem}
\newtheorem{proposition}[theorem]{Proposition}
\newtheorem{lemma}[theorem]{Lemma}
\theoremstyle{remark}
\newtheorem{remark}[theorem]{Remark}
\usepackage{tikz}
\newcommand{\R}{\mathbb{R}}
\newcommand{\Ann}{\mathcal{A}}
\newcommand{\Lst}{L_\ast}
\newcommand{\Ix}{\mathcal I}
\newcommand{\Jx}{\mathcal J}
\DeclareMathOperator{\supp}{supp}

\title{An all-orders obstruction to boundary-free\\ positivity bootstraps of Feynman integrals}
\author{Daniel Keren\\ Department of Computer Science, University of Haifa\\ \texttt{dkeren@ds.haifa.ac.il}}
\date{}

\begin{document}
\maketitle

\begin{abstract}
Positivity bootstraps compute a convergent Feynman integral as the total mass of a measure on the Feynman-parameter simplex, constrained by moment positivity and integration-by-parts (IBP) relations. We study the relations that carry no boundary data: those generated by differential operators that are tangent to the faces of the simplex and annihilate the parametric integrand. For the massless two-loop kite in four dimensions, whose value is $6\zeta(3)$, we prove that the Dirac measures at the five vertices of the simplex satisfy all such relations, of every order and degree. Consequently, the upper bound of the bootstrap is infinite at every level, for every choice of these relations, while the lower bound converges. In the proof, these Dirac measures arise as limits of rescaled measures supported on the zero sets of the two Symanzik polynomials, which are tangent to each other along two edges of the simplex. With arbitrary internal masses, the Dirac measures at four of the five vertices still satisfy all tangent relations. For the massless kite, five first-order positivity inequalities, added to an explicit finite set of tangent relations, remove the five Dirac measures, and both bounds then converge to $6\zeta(3)$.
\end{abstract}

\noindent\textbf{Keywords:} Feynman integrals; positivity bootstrap; integration-by-parts identities; parametric annihilators; truncated moment problem; semidefinite programming

\noindent\textbf{MSC 2020:} 81Q30 (primary); 81T18, 44A60, 90C22

\section{Introduction}

Semidefinite bootstraps have recently been applied to Feynman integrals. In \cite{Zeng2023} linear relations among integrals, obtained from integration by parts (IBP), are combined with the positivity of integrals with nonnegative integrands in a semidefinite program; the resulting two-sided bounds are rigorous and are observed to converge rapidly. Related methods use complete monotonicity and the Stieltjes property of Feynman integrals as functions of the kinematics \cite{DitschHennRaman2025,BrochetEtAl2026}, or, for phase-space integrals, dimensional recurrence relations \cite{Pikelner2026}. Whether such bootstraps converge, and which relations they need, is open in general. For the Stieltjes bootstrap it is noted in \cite[Sect.~3.4]{BrochetEtAl2026} that the bounds do not converge when a homogeneous solution of the underlying differential equations is itself a Stieltjes function.

We study this question for a single integral in Feynman-parameter space, at a fixed dimension. The integral is the total mass of a positive measure on the simplex, and the linear relations are obtained from differential operators $P$ with $Pu=0$, where $u$ is the parametric integrand, by IBP. If $P$ is written in the operators $\theta_i=x_i\,\partial/\partial x_i$, it is tangent to every face of the simplex and no boundary terms arise (Lemma~\ref{lem:ibp}). Such relations depend only on the integrand, unlike \cite{Zeng2023}, where all integrals are reduced to master integrals by IBP and dimension-shift identities, and the values of the master integrals of the graphs with contracted lines (sub-sectors) must be provided. In parameter space such integrals arise as boundary terms, on the faces of the simplex, of relations generated by operators that are not tangent \cite{BitounBognerKlausenPanzer2019}; for the  integral studied here the simplest of them diverge in four dimensions (Remark~\ref{rem:bdata}).

We ask whether the tangent relations alone determine the integral. The answer is decided by the positive measures on the zero set $Z$ of the integrand's denominator that satisfy the homogeneous relations: if there is a nonzero one, the upper bound is infinite at every level of the bootstrap, that is, at every degree of truncation, and otherwise both bounds converge (Proposition~\ref{prop:frame}). Our main result (Theorem~\ref{thm:main}) is that for the massless two-loop kite in $\mathsf d=4$, whose value is $6\zeta(3)$ \cite{ChetyrkinKataevTkachov1980}, the answer is negative \emph{at all orders}: the Dirac measures (atoms) at the five vertices of the simplex satisfy every tangent IBP relation, of every order and every coefficient degree, and their nonnegative combinations are the only positive measures on $Z$ that satisfy all these relations. Hence the upper bound is $\infty$ at every level, whatever tangent relations are used, while the lower bound converges. With arbitrary internal masses, four of the five atoms still satisfy all tangent relations. For the massless kite, five explicit first-order positivity inequalities, added to an explicit finite set of tangent relations, remove the atoms, and both bounds then converge to $6\zeta(3)$.

Computations in finite classes of operators can be misleading, which is why we prove the statement at all orders: for the massless planar double box in $\mathsf d=6$ the uniform measures on two edges satisfy all tangent relations of low order and coefficient degree, so that these relations give an infinite upper bound, and exact certificates show that this obstruction disappears once operators of order two with cubic coefficients are included (Remark~\ref{rem:dbox}). For the kite the proof (Section~\ref{sec:proof}) covers all operators. Every annihilator of the integrand also annihilates certain measures supported on the zero sets of the two Symanzik polynomials $U$ and $F$ outside the simplex (by boundary values of rational functions \cite{Hormander}). Regularized by small powers of the coordinates, as in the theory of Bernstein-Sato polynomials (see e.g.\ \cite{Saito2007}), and rescaled, these measures converge to measures on the two edges of the simplex along which the zero sets of $U$ and $F$ are tangent, and to the atoms. That no other positive measures on $Z$ satisfy the relations, and that the inequalities remove the atoms, is shown in Section~\ref{sec:cert} with exact certificates.

A failure of a related bootstrap, the quantum-mechanical one, at a fixed truncation, was exhibited in \cite{Keren2026}; there the failing objects are spurious moment vectors at finite level, while here they are measures satisfying the relations of all orders.

\section{Setting}\label{sec:setting}

Let $x=(x_0,\dots,x_{n-1})$, $h=x_0+\dots+x_{n-1}$, $S=\{x\ge0,\ h=1\}$, let $e_0,\dots,e_{n-1}$ be its vertices (the unit vectors), and let $\lambda$ be the measure on $S$ defined by $\int_Sf\,d\lambda=\int_{\R_+^n}f(x)\,\delta(1-h(x))\,d^nx$. A \emph{form} is a homogeneous polynomial. Let $G$ be a nonzero form of degree $n$ with nonnegative coefficients, $u=1/G$, and assume $u\in L^1(S,\lambda)$. On $S$, $G$ is a sum of nonnegative monomials, so whether $G(x)=0$ depends only on which coordinates of $x$ vanish; hence $G>0$ on the relative interior of $S$, and $Z=S\cap\{G=0\}$ is a union of open faces of $S$. For $T\subseteq\{0,\dots,n-1\}$ we also write $T$ for the open face $\{x\in S:x_i>0\Leftrightarrow i\in T\}$ of $S$, for example $(0,1)$ for the open edge between $e_0$ and $e_1$. Put
\[
\Lst(p)=\int_S p\,u\,d\lambda ,\qquad I=\Lst(h^D)\quad(D\ge0).
\]
Let $\theta_i=x_i\partial_i$. For an index $i$ and a smooth function $f$ homogeneous of degree $-n$ (i.e.\ $f(sx)=s^{-n}f(x)$ for $s>0$) supported, in $S$, in a compact subset of the open simplex, computing in the chart $x_k=1$ with $k\ne i$ (that is, in the coordinates $y=(x_j)_{j\ne k}$ on the hyperplane $\{x_k=1\}$; a homogeneous function is determined on $\{x_k>0\}$ by its restriction to this hyperplane) gives
\begin{equation}\label{eq:chart}
\int_S f\,d\lambda=\int_{\R_+^{n-1}} f|_{x_k=1}\,dy ,\qquad \int_S(\theta_i+1)f\,d\lambda=\int\partial_{y_i}(y_if)\,dy=0 .
\end{equation}
For $i=k$, use $\theta_k+1=-\sum_{i\ne k}(\theta_i+1)$ on functions of degree $-n$.

\paragraph{Tangent operators and relations.}
A \emph{tangent operator} is $P=\sum_{|g|\le J}c_g(x)\,\theta^g$, $g\in\mathbb N^n$, where $\theta^g=\theta_0^{g_0}\cdots\theta_{n-1}^{g_{n-1}}$ and the $c_g$ are forms of a common degree $d=d_P$; $J=J_P$ is the order of $P$. Write $\Ann$ for the set of tangent operators that annihilate $u$, i.e.\ for which the rational function $Pu$ is identically zero. For $P$ tangent and a form $p$ put
\begin{equation}\label{eq:N}
N_P(p)=h^{e+J}\sum_g(-1)^{|g|}(\theta+1)^g\Bigl(\frac{c_g\,p}{h^e}\Bigr),\qquad e=\deg p+d .
\end{equation}
Each application of $\theta_i$ raises the power of $h$ in the denominator by at most one, so $N_P(p)$ is a form of degree $\deg p+d+J$; clearly $N_P(hp)=hN_P(p)$.

\begin{lemma}[no boundary terms]\label{lem:ibp}
Let $P$ be tangent, with $Pu\in L^1(S,\lambda)$. Then $\Lst(N_P(p))=\int_S p\,(Pu)\,d\lambda$ for every form $p$. In particular $\Lst(N_P(p))=0$ if $P\in\Ann$.
\end{lemma}

\begin{proof}
On $S$, $N_P(p)=\sum_g(-\theta-1)^g\psi_g$ with $\psi_g=c_gp/h^e$ of degree $0$. Let $\eta\in C^\infty(\R)$ vanish on $[0,1]$ and equal $1$ on $[2,\infty)$, and put $\eta_\varepsilon(x)=\prod_i\eta(x_i/(\varepsilon h))$. On the support of $\eta_\varepsilon\psi_g$ the function $u$ is smooth, and \eqref{eq:chart} gives $\int_S((-\theta_i-1)\phi)\,w\,d\lambda=\int_S\phi\,\theta_iw\,d\lambda$ whenever $\phi w$ has degree $-n$ and compact support in the open simplex. Hence $\int_S\sum_g(-\theta-1)^g(\eta_\varepsilon\psi_g)\,u\,d\lambda=\int_S\eta_\varepsilon\,(p/h^e)\,Pu\,d\lambda$. Since $\theta_j\,\eta(x_i/(\varepsilon h))=\eta'(s)\,s\,(\delta_{ij}-x_j/h)$ with $s=x_i/(\varepsilon h)$, all $\theta$-derivatives of $\eta_\varepsilon$ are bounded uniformly in $\varepsilon$ and vanish outside the slabs $\varepsilon h\le x_i\le2\varepsilon h$. By the Leibniz rule the integrands are bounded uniformly in $\varepsilon$ times $u$, resp.\ $|Pu|$, and converge pointwise on the open simplex. Dominated convergence as $\varepsilon\to0$ gives the claim.
\end{proof}

\begin{lemma}[values at vertices]\label{lem:vertex}
For every tangent operator $P$, every form $p$ and every vertex $e_j$ of $S$,
\[
N_P(p)(e_j)=\alpha_j(P)\,p(e_j),\qquad \alpha_j(P)=\sum_g(-1)^{|g|}c_g(e_j).
\]
\end{lemma}

\begin{proof}
Let $\phi$ be homogeneous of degree $0$ and smooth near $e_j$. For $i\ne j$, $\theta_i\phi$ vanishes at $e_j$ because of the factor $x_i$; by Euler's relation $\theta_j\phi=-\sum_{i\ne j}\theta_i\phi$ also vanishes there. So $((\theta_i+1)\phi)(e_j)=\phi(e_j)$ for every $i$, the result is again of degree $0$, and by induction $((\theta+1)^g\phi)(e_j)=\phi(e_j)$. Apply this to $\phi=c_gp/h^e$ and use $h(e_j)=1$.
\end{proof}

We call the Dirac measure $\delta_{e_j}$ the \emph{atom} at $e_j$ and $\alpha_j(P)$ the \emph{atom value} of $P$ at $e_j$. By Lemma~\ref{lem:vertex}, $\delta_{e_j}$ satisfies all relations $N_P(x^a)$ of a given $P$ if and only if $\alpha_j(P)=0$.

\paragraph{The bootstrap.}
Let $\Sigma_D$ be the cone of forms $\sum x^\beta q^2$ of degree $D$ (finite sums, $\beta\in\mathbb N^n$, $q$ forms). For a set $\mathcal P\subseteq\Ann$ and $D\ge\deg G$, a linear functional $L$ on forms of degree $D$ is \emph{feasible at level $D$} if
\begin{itemize}
\item[(P)] $L(\sigma)\ge0$ for $\sigma\in\Sigma_D$;
\item[(G)] $L(Gx^a)=\int_Sx^a\,d\lambda$ for $|a|=D-n$;
\item[(R)] $L(N_P(x^a))=0$ for $P\in\mathcal P$ and $|a|=D-d_P-J_P$.
\end{itemize}
Let $u_D$, $l_D$ be the supremum and infimum of $L(h^D)$ over all feasible $L$. By Lemma~\ref{lem:ibp}, $\Lst$ is feasible, so $l_D\le I\le u_D$.

\paragraph{Inequalities.} The bootstrap can be strengthened by inequality constraints of the following type. Let $V=\sum_iQ_i\theta_i$ with forms $Q_i$ of degree one and $K$ a form of degree one, such that
\[
W=V(G)-KG
\]
has nonnegative coefficients, and put $M=-V-K$. Then $Mu=W/G^2$, and $|W|\le CG$ on $S$ because $0\le\theta_iG\le(\deg G)\,G$ coefficientwise, so $|Mu|\le Cu$ is integrable. Hence $\Lst(N_M(\sigma))=\int_S\sigma\,W/G^2\,d\lambda\ge0$ for $\sigma\ge0$ on $S$ (Lemma~\ref{lem:ibp}), and we may impose
\begin{itemize}
\item[(I)] $L(N_M(\sigma))\ge0$ for $\sigma\in\Sigma_{D-2}$ and all pairs $(V,K)$ in a fixed finite set $\mathcal V$ of such pairs.
\end{itemize}
Let $\mathcal C(\mathcal P)$ be the set of finite positive Borel measures $\nu$ on $Z$ with $\nu(N_P(x^a))=0$ for all $P\in\mathcal P$ and all $a$.

\begin{proposition}\label{prop:frame}
\begin{itemize}
\item[(a)] If $\mathcal C(\mathcal P)\ne\{0\}$, then $u_D=\infty$ for every $D$. In particular this holds if some vertex $e_j\in Z$ has $\alpha_j(P)=0$ for all $P\in\mathcal P$.
\item[(b)] $l_D\to I$ as $D\to\infty$.
\item[(c)] If $\mathcal C(\mathcal P)=\{0\}$, then $u_D<\infty$ for large $D$ and $u_D\to I$.
\item[(d)] Suppose $\mathcal C(\mathcal P)\subseteq\{\sum_{j\in J_0}a_j\delta_{e_j}:a_j\ge0\}$ and for every $j\in J_0$ some $(V,K)\in\mathcal V$ has $\alpha_j(-V-K)<0$. Then $u_D\to I$, where $u_D$ is now the supremum over the functionals that satisfy (P), (G), (R) and (I).
\end{itemize}
\end{proposition}

\begin{proof}
(a) For $0\ne\nu\in\mathcal C(\mathcal P)$ and $t\ge0$, $\Lst+t\nu$ satisfies (P) because $\nu\ge0$, (G) because $G=0$ on $\supp\nu$, and (R) by definition; its objective is $I+t\,\nu(S)$. The second statement follows from Lemma~\ref{lem:vertex}.

(b), (c), (d): Let $L_D$ be feasible with masses $m_D=L_D(h^D)$. Every monomial $x^\beta$ of degree $D$ lies in $\Sigma_D$, and the coefficients of $x^ah^{D-|a|}$ are dominated by those of $h^D$; so $0\le L_D(x^ah^{D-|a|})\le m_D$. If the $m_D$ are bounded, a diagonal argument gives a subsequence along which $L_D(x^ah^{D-|a|})$ converges for every $a$; the limits define a linear functional $L_\infty$ on all forms with $L_\infty(hp)=L_\infty(p)$, which is nonnegative on every $\Sigma_k$. By P\'olya's theorem \cite{Polya1928} every form positive on $S$ becomes a form with positive coefficients after multiplication by a power of $h$, so $L_\infty\ge0$ on forms nonnegative on $S$ (add $\varepsilon h^k$), $|L_\infty(p)|\le L_\infty(1)\max_S|p|$, and by the Riesz representation theorem $L_\infty(p)=\int_Sp\,d\mu$ for a positive measure $\mu$ on $S$. Condition (G) for all $a$ gives $G\mu=\lambda$, so $\mu=\lambda/G+\nu$ with $\nu\ge0$ supported on $Z$, and (R) together with Lemma~\ref{lem:ibp} gives $\nu\in\mathcal C(\mathcal P)$; here $N_P(hp)=hN_P(p)$ ensures that every relation of a fixed degree is implied at all higher levels. Hence $\mu(S)\ge I$, which proves (b) with near-optimal $L_D$ for $l_D$; the argument is unchanged if (I) is imposed.

For (c), let $L_D$ be feasible with $m_D\ge\min(u_D,D)-1/D$. If the $m_D$ are unbounded, pass to a subsequence with $m_D\to\infty$; the same argument applied to $L_D/m_D$ gives a probability measure on $Z$ in $\mathcal C(\mathcal P)$ (the right-hand side of (G) vanishes in the limit), a contradiction; so the $m_D$ are bounded, and every limit is $\lambda/G+\nu$ with $\nu\in\mathcal C(\mathcal P)=\{0\}$. Hence $m_D\to I$, so $u_D\le m_D+1/D<D$ for large $D$, and $u_D\to I$.

For (d), let $L_D$ be feasible, now also with (I) imposed, with $m_D\ge\min(u_D,D)-1/D$ as in (c). First suppose that the $m_D$ are unbounded, and pass to a subsequence with $m_D\to\infty$. As in (c), $L_D/m_D$ gives a probability measure $\hat\nu\in\mathcal C(\mathcal P)$, now also with $\hat\nu(N_M(\sigma))\ge0$. So $\hat\nu=\sum_{j\in J_0}a_j\delta_{e_j}$. For $j\in J_0$ let $M=-V-K$ with $(V,K)\in\mathcal V$ and $\alpha_j(M)<0$; then $\sigma=x_j^2$ in (I) gives $a_j\,\alpha_j(M)\ge0$ by Lemma~\ref{lem:vertex}, so $a_j=0$ for all $j\in J_0$, a contradiction. Hence the $m_D$ are bounded, and every limit is $\mu=\lambda/G+\sum_{j\in J_0}a_j\delta_{e_j}$. Taking $\sigma=x_j^{2k}$ in (I), with $M$ as before, $\int_Sx_j^{2k}W/G^2\,d\lambda+a_j\alpha_j(M)\ge0$, and the integral tends to $0$ as $k\to\infty$ by dominated convergence. Hence all $a_j=0$ and $\mu(S)=I$, and we conclude as in (c).
\end{proof}

\section{The massless kite}\label{sec:kite}

\begin{figure}[ht]
\centering
\begin{tikzpicture}[scale=1.3,thick,
  v/.style={circle,fill,inner sep=1.5pt}]
\node[v,label=below:$a$] (a) at (-1.5,0) {};
\node[v,label=below:$b$] (b) at (1.5,0) {};
\node[v,label=above:$c$] (c) at (0,1) {};
\node[v,label=below:$d$] (d) at (0,-1) {};
\draw[->] (-2.6,0) -- node[above]{$p$} (-2.0,0);
\draw (-2.6,0) -- (a);
\draw (b) -- (2.6,0);
\draw[->] (b) ++(0.5,0) -- node[above]{$p$} (2.6,0);
\draw (a) -- node[above left]{$0$} (c);
\draw (a) -- node[below left]{$1$} (d);
\draw (c) -- node[above right]{$2$} (b);
\draw (d) -- node[below right]{$3$} (b);
\draw (c) -- node[right]{$4$} (d);
\end{tikzpicture}
\caption{The kite. Lines are labeled by the indices of their Feynman parameters.}
\label{fig:kite}
\end{figure}
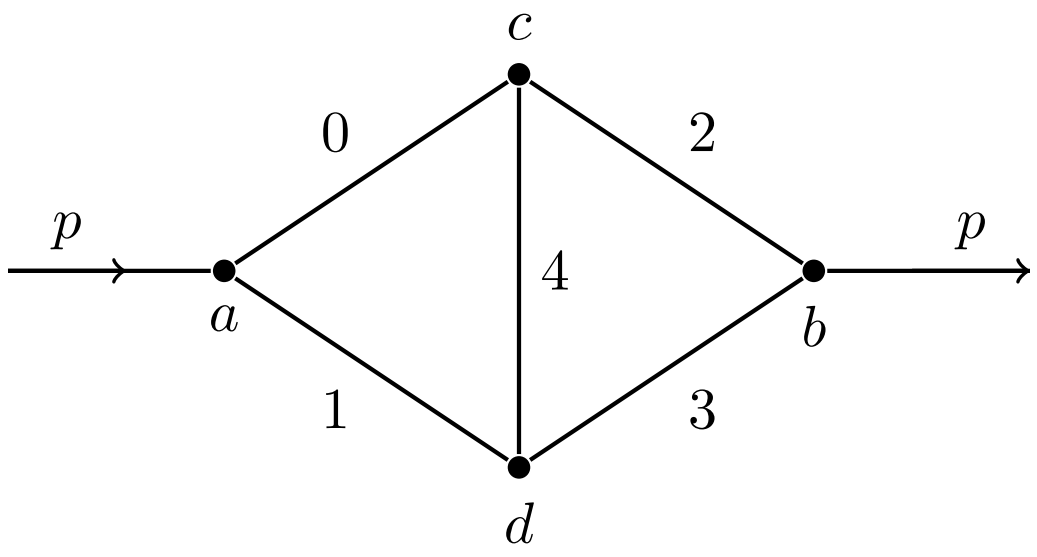

The kite is the two-loop propagator graph with four vertices $a,b,c,d$  and five lines (we reserve \emph{edge} for the edges of $S$), labeled $0:(a,c)$, $1:(a,d)$, $2:(c,b)$, $3:(d,b)$, $4:(c,d)$, with the external momentum $p$ entering at $a$ and leaving at $b$
(Figure~\ref{fig:kite}). With $p^2=1$ the Symanzik polynomials are
\[
U=(x_0+x_1)(x_2+x_3)+x_4(x_0+x_1+x_2+x_3),\quad F=x_0x_1(x_2+x_3)+x_2x_3(x_0+x_1)+x_4(x_0+x_2)(x_1+x_3).
\]

With the measure $d^{\mathsf d}k/\pi^{\mathsf d/2}$ per loop in $\mathsf d$ space-time dimensions, the Euclidean integral of a graph with $n$ lines and $\ell$ loops, with unit propagator powers, is $\Gamma(n-\ell\mathsf d/2)\int_SU^{n-(\ell+1)\mathsf d/2}F^{-(n-\ell\mathsf d/2)}\,d\lambda$; for $n=5$, $\ell=2$, $\mathsf d=4$ the prefactor is $\Gamma(1)=1$ and the integrand is
\[
u=\frac1{UF},\qquad G=UF,\qquad I=\int_S\frac{d\lambda}{UF}=6\zeta(3)\quad\text{\cite{ChetyrkinKataevTkachov1980}}.
\]
 The integral converges: $U$ and $F$ have eight monomials each, all with coefficient one, and $(1,\dots,1)$ is the uniform average of the $64$ sums of an exponent vector of $U$ and one of $F$, hence lies in the relative interior of the four-dimensional Newton polytope of $G$; convergence follows from the Newton-polytope criterion for integrals of rational functions with positive coefficients \cite{NilssonPassare2013,BerkeschForsgardPassare2014}. With internal masses $m_e$, the polynomial $F$ is replaced by $F_m=F+(\sum_em_e^2x_e)U$; for $m_e^2\ge0$ we have $F_m\ge F$ on $S$, so $1/(UF_m)$ is integrable as well.

$U$ vanishes on $S$ exactly on the closed edges $[e_0,e_1]$, $[e_2,e_3]$ and at $e_4$; $F$ vanishes exactly on the closures of the two-faces $(0,2,4)$, $(1,3,4)$ and on all ten closed edges. So $Z=S\cap\{UF=0\}$ is the union of $17$ open faces of $S$, which we call the strata of $Z$: $2$ two-faces, $10$ edges, $5$ vertices. Both $U$ and $F$ are invariant under the permutations $\tau=(0\,2)(1\,3)$ and $\tau'=(0\,1)(2\,3)$ of the variables. For an operator $P$ let $P^\tau$ be $P$ with the variables permuted by $\tau$, and similarly $P^{\tau'}$; then $P^\tau,P^{\tau'}\in\Ann$ for $P\in\Ann$.

For $P=\sum_gc_g\theta^g$ and the edge $T=(0,1)$, define the restricted operator, acting on functions of $(x_0,x_1)$ homogeneous of degree $-2$,
\[
P_T=\sum_g(-1)^{g_2+g_3+g_4}\,c_g(x_0,x_1,0,0,0)\,\theta_0^{g_0}\theta_1^{g_1},
\]
and similarly for $(2,3)$, with the roles of $(x_0,x_1)$ and $(x_2,x_3)$ exchanged. Put $B=x_0+x_1$,
\[
\omega_0=\frac1{x_0B},\qquad \omega_1=\frac1{x_1B}.
\]

\begin{theorem}\label{thm:main}
Let $u=1/(UF)$ be the integrand of the massless kite in $\mathsf d=4$ and $\Ann$ the set of all tangent operators $P=\sum_gc_g\theta^g$, of any order and any coefficient degree, with $Pu=0$. Then
\begin{itemize}
\item[(a)] For every $P\in\Ann$, $P_T\omega_0=P_T\omega_1=0$ on the open edge $T=(0,1)$; likewise on $(2,3)$ with $(x_0,x_1)$ replaced by $(x_2,x_3)$.
\item[(b)] For every $P\in\Ann$ and $j=0,\dots,4$, $\alpha_j(P)=\sum_g(-1)^{|g|}c_g(e_j)=0$. Equivalently, each $\delta_{e_j}$ satisfies every tangent IBP relation.
\item[(c)] For every $\mathcal P\subseteq\Ann$, $u_D=\infty$ at every level $D\ge5$, and $l_D\to6\zeta(3)$.
\item[(d)] $\mathcal C(\Ann)=\{\sum_{j=0}^4a_j\delta_{e_j}:a_j\ge0\}$. The inclusion $\subseteq$ already holds for a finite subset $\mathcal P_0\subset\Ann$ ($\mathcal P_0$ consists of seven operators and is defined in Section~\ref{sec:cert}).
\item[(e)] Let $V_j=h\sum_i\theta_i-2x_j\sum_{i\ne j}\theta_i$ and $K=-h$. Then $W_j=V_j(G)-KG$ has nonnegative coefficients and $\alpha_j(-V_j-K)=-2$. With these five inequalities and any $\mathcal P_0\subseteq\mathcal P\subseteq\Ann$, $u_D\to6\zeta(3)$ and $l_D\to6\zeta(3)$.
\item[(f)] Statement (a), and (b) for $j=0,1,2,3$, hold for every tangent operator $P$ with $P\bigl(1/(UF_m)\bigr)=0$, for arbitrary real $m_e^2$. For $m_e^2\ge0$ the upper bound of the massive bootstrap is therefore $\infty$ at every level.
\end{itemize}
\end{theorem}

The densities $\omega_0,\omega_1$ of (a) are not integrable, at $e_1$ and $e_0$ respectively, and by Section~\ref{sec:cert} every finite positive measure on the edge $(0,1)$ that satisfies the relations is zero; likewise on $(2,3)$. So these edges carry no obstruction.

\begin{remark}[no finite level is exact]\label{rem:finite}
For every $\mathcal P\subseteq\Ann$ and every level $D$ the bounds are strict, $l_D<6\zeta(3)<u_D$, even when the inequalities of (e) are imposed. Indeed, by (b) and Lemma~\ref{lem:vertex} the functional $p\mapsto p(e_j)$ vanishes on all $Gx^a$ and all $N_P(x^a)$, $P\in\Ann$, and maps $N_M(\sigma)$ to $\alpha_j(M)\,\sigma(e_j)$ for each of the operators $M=-V_i-K$ of (e). Moreover $\Lst(\sigma)$ and $\Lst(N_M(\sigma))=\int_S\sigma\,W/G^2\,d\lambda$ are positive for every nonzero form $\sigma$ that is nonnegative on $S$. The forms of a given degree that are nonnegative on $S$ and have $\max_S\sigma=1$ form a compact set, on which both functionals are continuous and positive, and therefore bounded below by some $r_0>0$; since $\sigma(e_j)\le\max_S\sigma$, both are at least $r_0\,\sigma(e_j)$ for every form $\sigma$ of that degree that is nonnegative on $S$. Hence, for $r>0$ small compared with $r_0$, the functional $L(p)=\Lst(p)\pm r\,p(e_j)$ is feasible at level $D$, and $L(h^D)=6\zeta(3)\pm r$.
\end{remark}

\section{Proof of (a), (b) and (f)}\label{sec:proof}

\subsection{Charts}\label{sec:charts}
Let $f$ be homogeneous of degree $-5$ and $\phi(y)=f(1,y)$, $y=(x_1,\dots,x_4)$. Then $\theta_if$ corresponds to $\theta_{y_i}\phi$ for $i\ge1$, and $\theta_0f$ to $(-5-\sum_{i\ge1}\theta_{y_i})\phi$. Hence $P$ acts in the chart $x_0=1$ as
\[
P_{\rm ch}=\sum_gc_g(1,y)\Bigl(-5-\sum_{i\ge1}\theta_i\Bigr)^{g_0}\theta_1^{g_1}\cdots\theta_4^{g_4}=\sum_by^b\,\kappa_b(\theta),
\]
with polynomials $\kappa_b$ in $\theta=(\theta_1,\dots,\theta_4)$. It has polynomial coefficients, and $Pu=0$ if and only if $P_{\rm ch}u(1,y)=0$, an identity of rational functions valid in every real orthant of the chart. Let $\delta(y)=\delta(x_1)\cdots\delta(x_4)$ be the Dirac measure at the origin of the chart, which is the vertex $e_0$. Since $x_i\delta(x_i)=0$, $\theta_i\delta(x_i)=-\delta(x_i)$, and $-5-\sum_{i\ge1}\theta_i=-1$ at $\theta=(-1,\dots,-1)$,
\begin{equation}\label{eq:atom}
P_{\rm ch}\,\delta(y)=\kappa_0(-1,-1,-1,-1)\,\delta(y)=\alpha_0(P)\,\delta(y).
\end{equation}
Similarly in the chart $x_j=1$. In the same way,
\begin{equation}\label{eq:edgechart}
P_{\rm ch}\bigl[\gamma(x_1)\,\delta(x_2,x_3,x_4)\bigr]=\Bigl[\sum_{b=(b_1,0,0,0)}x_1^{b_1}\kappa_b(\theta_1,-1,-1,-1)\,\gamma\Bigr]\,\delta(x_2,x_3,x_4),
\end{equation}
and the operator in brackets is $P_T$ in the chart $x_0=1$ (on degree $-2$, $\theta_0=-2-\theta_1$). So (a) is equivalent to $P_{\rm ch}[\omega_i(1,x_1)\,\delta(x_2,x_3,x_4)]=0$ for $x_1>0$, and $\alpha_0(P)=0$ is equivalent to $P_{\rm ch}\,\delta(y)=0$.

\subsection{Measures annihilated by \texorpdfstring{$P$}{P} and their regularization}\label{sec:meas}

\begin{lemma}[boundary values]\label{lem:bv}
Let $U,F$ be real polynomials on $\R^m$ and $\Omega\subseteq\R^m$ open, with $\nabla U\ne0$ and $F\ne0$ on $\{U=0\}\cap\Omega$. Let $P=\sum_\alpha a_\alpha(y)\partial^\alpha$ be a linear differential operator with polynomial coefficients (not necessarily tangent) such that the rational function $P(1/(UF))$ is identically zero. Then $P[\delta(U)/F]=0$ and $P[\delta(U)/|F|]=0$ in the space $\mathcal D'(\Omega)$ of distributions on $\Omega$, where $\delta(U)$ is the measure $dS/|\nabla U|$ on $\{U=0\}\cap\Omega$ and $dS$ is the surface measure. The same holds with $U$ and $F$ exchanged.
\end{lemma}

\begin{proof}
The claim is local; near a point of $\{U=0\}\cap\Omega$ choose a constant vector $w$ with $\nabla U\cdot w>0$. For small real vectors $\xi$ in a cone around $w$, $\operatorname{Im}U(y\pm i\xi)=\pm\nabla U(y)\cdot\xi+O(|\xi|^3)$; so near the point $1/U$ and $1/(UF)$ are analytic at $y\pm i\xi$ and bounded by a constant times $1/|\xi|$, and therefore $1/U(y\pm i\varepsilon w)$ and $u_\varepsilon^\pm(y)=1/(UF)(y\pm i\varepsilon w)$ converge in $\mathcal D'$ as $\varepsilon\to0^+$ \cite[Sect.~3.1]{Hormander}. Let $U_\pm^{-1}$ and $u^\pm$ be the limits; then $u^\pm=U_\pm^{-1}/F$, because $1/F(y\pm i\varepsilon w)\to1/F$ in $C^\infty$. Since $P(1/(UF))=0$ holds at complex points, $\sum a_\alpha(y\pm i\varepsilon w)\partial^\alpha u_\varepsilon^\pm=0$, so $Pu_\varepsilon^\pm=\varepsilon R_\varepsilon$ with $R_\varepsilon=\sum b_\alpha(y,\varepsilon)\partial^\alpha u^\pm_\varepsilon$, $b_\alpha$ polynomial. $R_\varepsilon$ converges in $\mathcal D'$, hence is bounded, and $Pu^\pm=0$. Since $U$ is real, $1/U(y-i\varepsilon w)-1/U(y+i\varepsilon w)=2i\operatorname{Im}U(y+i\varepsilon w)/|U(y+i\varepsilon w)|^2$. As $\operatorname{Re}U(y+i\varepsilon w)=U+O(\varepsilon^2)$ and $\operatorname{Im}U(y+i\varepsilon w)=\varepsilon\,(\nabla U\cdot w+O(\varepsilon^2))$, the substitution $U=\varepsilon s$, in local coordinates of which $U$ is one, shows that this converges to $2\pi i\,\delta(U)$. So $u^--u^+=(U_-^{-1}-U_+^{-1})/F=2\pi i\,\delta(U)/F$, and $P[\delta(U)/F]=0$. Finally, $F$ is continuous and nonzero on $\{U=0\}\cap\Omega$, hence of locally constant sign there; so near each point of $\{U=0\}\cap\Omega$, $\delta(U)/|F|=\pm\delta(U)/F$, and $P[\delta(U)/|F|]=0$ as well.
\end{proof}

Let $\Omega\subseteq\R^m$ be open, let $\Ix\subseteq\Jx$ be sets of indices of coordinates $y_i$ of $\R^m$, and $O=\{y\in\Omega:y_i>0\text{ for }i\in\Jx\}$. Let $P=\sum_by^b\kappa_b(\theta)$, a finite sum over $b\in\mathbb N^m$ with polynomials $\kappa_b$ in the operators $\theta_i=y_i\,\partial/\partial y_i$, let $1_{\Ix}$ be the indicator vector of $\Ix$, and for $t>0$ put $P_t=\sum_by^b\kappa_b(\theta-t1_{\Ix})$. For a measure $v$ on $O$ put $v_t=\prod_{i\in\Ix}y_i^t\,v$, extended by $0$ to $\Omega$.

\begin{lemma}[extension]\label{lem:ext}
Let $v$ be a positive Radon measure on $O$ with $Pv=0$ in $\mathcal D'(O)$, such that $v_t$ is locally finite on $\Omega$ for $0<t\le t_0$. Then $P_tv_t=0$ in $\mathcal D'(\Omega)$ for these $t$. If moreover $t\,v_t\to\Lambda$ or $t^2\,v_t\to\Lambda$ in $\mathcal D'(\Omega)$ as $t\to0^+$, then $P\Lambda=0$ in $\mathcal D'(\Omega)$.
\end{lemma}

\begin{proof}
For $i\in\Ix$ we have $\theta_i(y_i^tf)=y_i^t(\theta_i+t)f$ on $O$. Put $\rho_t=\prod_{i\in\Ix}y_i^t$, and let $P^+=\sum_b\kappa_b(-\theta-1)\,y^b$ and $P_t^+=\sum_b\kappa_b(-\theta-1-t1_{\Ix})\,y^b$ be the formal adjoints of $P$ and $P_t$. Then $P^+(\rho_t\psi)=\rho_t\,P_t^+\psi$ on $O$ for smooth $\psi$.

Let $\phi\in C^\infty_c(\Omega)$ and $\eta_\varepsilon(y)=\prod_{i\in\Jx}\eta(y_i/\varepsilon)$, with $\eta$ as in the proof of Lemma~\ref{lem:ibp}. Then $\rho_t\eta_\varepsilon\phi$, restricted to $O$, is a test function on $O$, so
\[
\int P_t^+(\eta_\varepsilon\phi)\,dv_t=\int P^+(\rho_t\eta_\varepsilon\phi)\,dv=\langle Pv,\rho_t\eta_\varepsilon\phi\rangle=0 .
\]
The $\theta$-derivatives of $\eta_\varepsilon$ are products of functions $[(s\,d/ds)^k\eta](y_i/\varepsilon)$, hence bounded uniformly in $\varepsilon$, and $P_t^+(\eta_\varepsilon\phi)=P_t^+\phi$ at any fixed point of $O$ once $\varepsilon$ is small. Since $v_t$ is finite on $\supp\phi$, dominated convergence gives $\int P_t^+\phi\,dv_t=0$, that is, $P_tv_t=0$ in $\mathcal D'(\Omega)$.

For the second assertion, expanding in $t$ gives $P_t^+\phi=P^+\phi+\sum_{k=1}^mt^k\phi_k$ with $\phi_k\in C_c^\infty(\Omega)$. Hence, for $j=1$, respectively $j=2$,
\[
0=\langle t^jv_t,P_t^+\phi\rangle=\langle t^jv_t,P^+\phi\rangle+\sum_{k=1}^mt^k\langle t^jv_t,\phi_k\rangle .
\]
As $t\to0^+$ the first term tends to $\langle\Lambda,P^+\phi\rangle$, and each $\langle t^jv_t,\phi_k\rangle$ tends to $\langle\Lambda,\phi_k\rangle$, so the sum tends to $0$. Thus $\langle\Lambda,P^+\phi\rangle=0$ for every $\phi$, that is, $P\Lambda=0$.
\end{proof}

\subsection{Structure of the kite}\label{sec:struct}
With $A=x_0+x_1+x_4$, $c=x_0x_1$, $\mu_1=x_0x_4+x_2A$, $\mu_2=x_1x_4+x_3A$,
\begin{equation}\label{eq:F1}
U=\mu_1+\mu_2,\qquad AF=cU+\mu_1\mu_2 .
\end{equation}
So $F=-\mu_1^2/A$ on $\{U=0\}$: the hypersurfaces $U=0$ and $F=0$ are tangent along $\{\mu_1=\mu_2=0\}$, which contains the edge $(0,1)$. In the chart $x_4=1$, with $A=1+x_0+x_1$, $q_1=A(x_0+x_2)-x_0^2$, $q_2=A(x_1+x_3)-x_1^2$,
\begin{equation}\label{eq:F2}
AF=q_1q_2-c^2,\qquad U=q_1+q_2-2c,\qquad \partial F/\partial x_2=q_2 .
\end{equation}

\subsection{The two edge densities: proof of (a)}\label{sec:pa}
Work in the chart $x_0=1$, $y=(x_1,x_2,x_3,x_4)$, so $A=1+x_1+x_4$. Let $\Omega=\{y\in\R^4:x_1>0\}$ and $O_1=\{y\in\Omega:x_2>0,\ x_4>0\}$. On $O_1$, $\partial U/\partial x_2=A>0$, and on $\{U=0\}\cap O_1$, $\mu_1=x_4+x_2A>0$, so $F=-\mu_1^2/A<0$. By Lemma~\ref{lem:bv}, $v_1=\delta(U)/|F|$ satisfies $P_{\rm ch}v_1=0$ on $O_1$ for every $P\in\Ann$. On $\{U=0\}\cap O_1$ we use the parameters $(x_1,x_4,z)$ with $z=x_4/\mu_1\in(0,1)$:
\[
x_2=\frac{x_4(1-z)}{zA},\quad x_3=-\frac{x_4(1+x_1z)}{zA},\qquad dv_1=\frac{dx_1\,dx_4\,dz}{A\,x_4}.
\]
Indeed, $(x_2,x_3)\mapsto(\mu_1,\mu_2)$ has Jacobian determinant $A^2$, so $dx_2\,dx_3=d\mu_1\,d\mu_2/A^2$; since $U=\mu_1+\mu_2$, integrating over $\mu_2$ with the factor $\delta(U)$, which sets $\mu_2=-\mu_1$, leaves $dx_1\,dx_4\,d\mu_1/A^2$; finally $|F|=\mu_1^2/A$ and $|dz/d\mu_1|=x_4/\mu_1^2$. So the mass of $v_1$ diverges logarithmically as $x_4\to0$. Apply Lemma~\ref{lem:ext} with $\Jx=\{2,4\}$ and $\Ix=\{4\}$, so that $v_{1,t}=x_4^t\,v_1$: for a continuous function $\phi$ with compact support in $\Omega$,
\[
\langle v_{1,t},\phi\rangle=\int_0^\infty\!dx_1\int_0^1\!dz\int_0^\infty x_4^{t-1}\,\frac{\phi(x_1,x_2,x_3,x_4)}A\,dx_4,
\]
with $x_2,x_3$ as above. Here $|\phi/A|\le\sup|\phi|$, and $\phi=0$ unless $x_4\le X$ and $x_1$ lies in a compact subset of $(0,\infty)$, for some $X$; so $v_{1,t}$ is locally finite. For fixed $x_1$ and $z$, $\phi(x_1,x_2,x_3,x_4)/A\to\phi(x_1,0,0,0)/(1+x_1)$ as $x_4\to0$, and the measures $t\,x_4^{t-1}dx_4$ on $(0,X]$ converge weakly to the Dirac measure at $0$ as $t\to0^+$. By dominated convergence in $(x_1,z)$, $t\,v_{1,t}\to(1+x_1)^{-1}\,\delta(x_2,x_3,x_4)$ in $\mathcal D'(\Omega)$. By Lemma~\ref{lem:ext}, $P_{\rm ch}[(1+x_1)^{-1}\delta(x_2,x_3,x_4)]=0$ on $\Omega$, and $(1+x_1)^{-1}=\omega_0(1,x_1)$; so $P_T\omega_0=0$ by \eqref{eq:edgechart}. The operator $(P^{\tau'})_T$ is $P_T$ with $x_0$ and $x_1$ exchanged, and this exchange maps $\omega_0$ to $\omega_1$; so $(P^{\tau'})_T\omega_0=0$ gives $P_T\omega_1=0$. In the same way, the two statements for $P^\tau$ are those for $P$ on the edge $(2,3)$.

\subsection{The five vertex atoms: proof of (b)}\label{sec:pb}
In the chart $x_0=1$, $\Lambda_1=\omega_1(1,x_1)\,\delta(x_2,x_3,x_4)=(x_1(1+x_1))^{-1}\delta(x_2,x_3,x_4)$ is a positive Radon measure on $\{y\in\R^4:x_1>0\}$ with $P_{\rm ch}\Lambda_1=0$ there, by (a). Apply Lemma~\ref{lem:ext} on $\R^4$ with $\Jx=\Ix=\{1\}$: the measures $x_1^t\Lambda_1=x_1^{t-1}(1+x_1)^{-1}\delta(x_2,x_3,x_4)$ are locally finite on $\R^4$, and $t\,x_1^t\Lambda_1\to\delta(y)$ as $t\to0^+$. Hence $P_{\rm ch}\,\delta(y)=0$, which is $\alpha_0(P)=0$ by \eqref{eq:atom}. The vertices $e_1,e_2,e_3$ follow, since $\alpha_1(P)=\alpha_0(P^{\tau'})$, $\alpha_2(P)=\alpha_0(P^\tau)$ and $\alpha_3(P)=\alpha_1(P^\tau)$.

For $e_4$ work in the chart $x_4=1$ with \eqref{eq:F2}, $y=(x_0,x_1,x_2,x_3)$, and let $O=\{y\in\R^4:x_0>0,\ x_1>0\}$. On $\{F=0\}\cap O$ we have $q_1q_2=c^2>0$, so $H_-=\{y\in O:F=0,\ q_1<0\}$ is open and closed in $\{F=0\}\cap O$. On $H_-$, $q_2<0$, hence $\partial F/\partial x_2=q_2\ne0$ and $U=q_1+q_2-2c<0$. Let $v$ be the measure $\delta(F)/|U|$ on $H_-$, extended by $0$ to $O$. Since $H_-$ is closed in $O$, $v$ is a Radon measure on $O$, and $P_{\rm ch}v=0$ on $O$: on the open set $O\cap\{q_1<0\}$ by Lemma~\ref{lem:bv}, and on the open set $O\setminus H_-$ because $v=0$ there. On $H_-$ we use the parameters $(x_0,x_1,z)$ with $z=q_1/(q_1-c)\in(0,1)$:
\[
x_2=-\frac{x_0}A\Bigl(1+\frac{x_1}{1-z}\Bigr),\quad x_3=-\frac{x_1}A\Bigl(1+\frac{x_0}z\Bigr),\qquad dv=\frac{dx_0\,dx_1\,dz}{A\,x_0x_1},
\]
since $(x_2,x_3)\mapsto(q_1,q_2)$ has Jacobian determinant $A^2$, $\delta(F)=A\,\delta(q_1q_2-c^2)=(A/|q_1|)\,\delta(q_2-c^2/q_1)$, $|U|=(q_1-c)^2/|q_1|$ on $H_-$ and $|dz/dq_1|=c/(q_1-c)^2$. So the mass of $v$ diverges logarithmically both as $x_0\to0$ and as $x_1\to0$. Apply Lemma~\ref{lem:ext} on $\R^4$ with $\Jx=\Ix=\{0,1\}$ (the coordinates $x_0,x_1$), so that $v_t=(x_0x_1)^t\,v$: for a continuous function $\phi$ with compact support,
\[
\langle v_t,\phi\rangle=\int_0^1\!dz\int_0^\infty\!\!\int_0^\infty(x_0x_1)^{t-1}\,\frac{\phi(x_0,x_1,x_2,x_3)}A\,dx_0\,dx_1,
\]
with $x_2,x_3$ as above. If $\supp\phi\subseteq\{|y|\le R\}$, this is at most $\sup|\phi|\,(R^t/t)^2$ in absolute value; so $v_t$ is locally finite. For fixed $z$, $\phi(x_0,x_1,x_2,x_3)/A\to\phi(0)$ as $(x_0,x_1)\to0$, and the measures $t^2(x_0x_1)^{t-1}dx_0\,dx_1$ on $(0,R]^2$ converge weakly to the Dirac measure at the origin as $t\to0^+$. By dominated convergence in $z$, $t^2v_t\to\delta(y)$ in $\mathcal D'(\R^4)$. Hence $P_{\rm ch}\,\delta(y)=0$ by Lemma~\ref{lem:ext}, which is $\alpha_4(P)=0$ by \eqref{eq:atom} in the chart $x_4=1$. This proves (b). The first half of (c) follows from Proposition~\ref{prop:frame}(a), since all five vertices lie in $Z$, and the second half is Proposition~\ref{prop:frame}(b).

\subsection{Internal masses: proof of (f)}
The function $u_m=1/(UF_m)$ is homogeneous of degree $-5$, and $F_m=F$ on $\{U=0\}$. Hence $\delta(U)/|F_m|=\delta(U)/|F|$, so the measure $v_1$ is unchanged, and the proofs of (a) and of (b) at $e_0,\dots,e_3$ apply with $\Ann$ replaced by the set of tangent annihilators of $u_m$. Where a symmetry is used, note that $Pu_m=0$ implies $P^\tau u_{\tau m}=0$, where $\tau m$ is the permuted mass vector, so the result for $\tau m$ applies; similarly for $\tau'$. For $m_e^2\ge0$ the integral converges and $e_0,\dots,e_3\in Z$, so Proposition~\ref{prop:frame}(a) applies.  The argument at $e_4$ does not extend. If, for example, $m_0^2>0$ and the other masses vanish, then \eqref{eq:F2} holds for $F_m$ with $q_1$, $q_2$ and $c$ each increased by $Am_0^2x_0$. So $c$ becomes $x_0(x_1+Am_0^2)$ and the measure $v$ becomes $dx_0\,dx_1\,dz/(Ax_0(x_1+Am_0^2))$, whose mass diverges only as $x_0\to0$; then $t^2v_t\to0$, and no conclusion about $e_4$ is obtained.

\section{The certificates: proof of (d) and (e)}\label{sec:cert}

\paragraph{(d), inclusion $\supseteq$.} This is (b).

\paragraph{(d), inclusion $\subseteq$.} Let $\mathcal P_0=\{X_1,\dots,X_5,P_\ast,P_\ast^\tau\}\subset\Ann$, where $X_1,\dots,X_5$ are of order one and $P_\ast$ is of order two, all with quadratic coefficients. They are too long to print (except $X_1$, given below), and all seven are listed in the ancillary file \texttt{kite\_d4.txt}. We order the strata of $Z$ by inclusion of their index sets: a stratum lies above $T$ if its index set contains $T$ strictly. For $a\in\mathbb N^5$ let $\supp(a)=\{i:a_i>0\}$. Let $\nu\in\mathcal C(\mathcal P_0)$ and write $\nu=\sum_T\nu_T$, where $\nu_T$ is the restriction of $\nu$ to the open stratum $T$ of $Z$. Since $\theta_i$ preserves the ideal $(x^a)$, $N_P(x^a)$ is divisible by $x^a$; if $\supp(a)=T$, it vanishes on every stratum whose index set does not contain $T$. We proceed from the top, i.e.\ from the two-faces down to the vertices. For the two two-faces $(0,2,4)$, $(1,3,4)$ and the eight edges other than $(0,1),(2,3)$ there are exact certificates: linear combinations of relation polynomials $N_P(x^a)$ with $\supp(a)=T$ whose restriction to $T$ is a nonzero polynomial with coefficients of one sign. Such a certificate $C$ forces $\nu_T=0$ once the strata above $T$ are known to carry no mass: the relations give $\int C\,d\nu=0$; $C$ vanishes on the strata other than $T$ that are not above $T$, and $\nu$ has no mass on those above $T$, so $\int_TC\,d\nu_T=0$; and $C$ has constant sign and no zeros on the open face $T$, where $x_i>0$ for $i\in T$. The certificates use $X_1,\dots,X_5$. For example,
\[
X_1=x_1(2x_2+3x_3+3x_4)+x_1(x_3+x_4)\,\theta_0+(x_1x_3+x_1x_4+x_3x_4)\,\theta_1+x_1(x_2+x_3+x_4)\,\theta_2 ,
\]
and $X_1u=0$ can be checked directly. Each certificate is a combination of two or three relation polynomials $N_{X_k}(x^{1_T})$, where $1_T$ is the indicator vector of $T$ (level $5$ for the edges, level $6$ for the two-faces); its restriction to $T$ is $x_i^2x_j^3$ for an edge $T=(i,j)$, $i<j$, and $\tfrac13x_i^2x_jx_k(x_ix_j+x_ix_k+x_jx_k)$ for a two-face $T=(i,j,k)$, $i<j<k$. The identities $X_ku=0$ and the restrictions of the certificates are verified in exact arithmetic (see the end of Section~\ref{sec:remarks}).

For the edge $T=(0,1)$, nothing in $Z$ lies above $T$. The operator $P_\ast$ satisfies $P_{\ast,T}=-R_2$ on functions of degree $-2$ (i.e.\ after $\theta_1=-2-\theta_0$), where
\[
R_2=B\bigl[B\theta_0^2+(3x_0+x_1)\theta_0+2x_0\bigr].
\]
The relations of $P_\ast$ with $\supp(a)=T$ involve $\nu_T$ only. To evaluate them, note that for $i\notin T$ the functions $(\theta_i+1)f$ and $f$ agree on $\{x_i=0\}$, and that for $i\in T$ the operator $\theta_i$ commutes with the restriction to the edge. In the chart $x_1=1$, $t=x_0$, $\vartheta=t\,d/dt$ of the edge, $\theta_0=\vartheta$ and $\theta_1=-\vartheta$ on functions of degree $0$, so \eqref{eq:N} gives on the edge
\[
\frac{N_P(x^a)}{h^{e+J}}=P_T^+\Bigl(\frac{t^{a_0}}{(1+t)^{e}}\Bigr),\qquad P_T^+=\sum_g(-1)^{g_2+g_3+g_4}(-\vartheta-1)^{g_0}(\vartheta-1)^{g_1}\circ c_g(t,1,0,0,0),
\]
and $P_T^+$ is the formal adjoint with respect to $dt$ of $P_T$ in this chart (where $\theta_0=\vartheta$, $\theta_1=-2-\vartheta$). Let $w$ be the image of $\nu_T$ in the chart, a finite positive measure on $(0,\infty)$. The relations say $\int P_{\ast,T}^+\psi\,dw=0$ for $\psi=t^{a_0}(1+t)^{-a_0-a_1-2}$, $a_0,a_1\ge1$. In the variable $s=t/(1+t)\in(0,1)$ we have $\vartheta=s(1-s)\,d/ds$ and $c_g(t,1,0,0,0)\,\psi=c_g(s,1-s,0,0,0)\,\phi$, where $\phi=(1+t)^2\psi$; for the $\psi$ above, $\phi=s^{a_0}(1-s)^{a_1}$. Hence $\int P_{\ast,T}^+\psi\,dw$ is linear in $\phi$, continuous in the $C^2[0,1]$ norm because $w$ is finite, and zero for $\phi$ in $s(1-s)\R[s]$, the span of the functions $s^{a_0}(1-s)^{a_1}$. This span is dense in $C_c^\infty(0,1)$ in that norm: for $\phi\in C_c^\infty(0,1)$, approximate $\phi/(s(1-s))$ in $C^2[0,1]$ by polynomials $q$; then $s(1-s)q\to\phi$. Since $\psi\mapsto(1+t)^2\psi$ maps $C_c^\infty(0,\infty)$ onto $C_c^\infty(0,1)$, $\int P_{\ast,T}^+\psi\,dw=0$ for all $\psi\in C_c^\infty(0,\infty)$, i.e.\ $R_2w=0$ in $\mathcal D'(0,\infty)$. In this chart $R_2/B=\vartheta\circ[(t+1)\vartheta+2t+1]$, so every distribution solution $w$ of $R_2w=0$ on $(0,\infty)$ satisfies $(t(t+1)w)'=\alpha$, i.e.\ $w=(\alpha t+\beta)/(t(t+1))=\alpha\omega_1+\beta\omega_0$. A nonnegative solution has $\alpha,\beta\ge0$ and is not integrable unless $\alpha=\beta=0$. So $\nu_T=0$; the same holds on $(2,3)$ with $P_\ast^\tau$. Hence $\nu$ has no mass on the two-faces and edges of $Z$, and is therefore a nonnegative combination of the atoms $\delta_{e_0},\dots,\delta_{e_4}$.

\paragraph{(e).} Expanding $W_j=V_j(G)-KG$ in exact arithmetic (see the end of Section~\ref{sec:remarks}): $W_0,\dots,W_3$ have $88$ monomials with smallest coefficient $4$, and $W_4$ has $87$ monomials with smallest coefficient $6$. The atom value is $\alpha_j(-V_j-K)=\sum_iQ_i(e_j)-K(e_j)=4\cdot(1-2)+1+1=-2$, where $Q_i=h-2x_j$ for $i\ne j$ and $Q_j=h$. Proposition~\ref{prop:frame}(b), (d) together with part (d) of the theorem gives (e).

\section{Remarks}\label{sec:remarks}

The results of Sections~\ref{sec:kite}--\ref{sec:cert} do not depend on the following remarks. Remark~\ref{rem:sharp} discusses how far the inequalities of Theorem~\ref{thm:main}(e) can be reduced; Remark~\ref{rem:dbox} shows, for the double box, why a proof at all orders is needed; Remark~\ref{rem:bdata} concerns relations generated by operators that are not tangent; and Remark~\ref{rem:noninteger} treats non-integer dimensions.

\begin{remark}[sharpness of Theorem~\ref{thm:main}(e)]\label{rem:sharp}
Write $M_j=-V_j-K$, with $V_j$ and $K$ as in Theorem~\ref{thm:main}(e), so that $V_j=\sum_iQ_i\theta_i$ with $Q_i=h-2x_j$ for $i\ne j$ and $Q_j=h$. Since $Q_i(e_k)=1$ for all $i$ when $k\ne j$, the atom values are $\alpha_k(M_j)=6-8\delta_{jk}$. So none of the five inequalities can be omitted: without the one for $M_j$, the functional $\Lst+t\delta_{e_j}$, $t\ge0$, satisfies (P), (G), (R) for every $\mathcal P\subseteq\Ann$ and, by Lemma~\ref{lem:vertex}, the remaining inequalities (I), since $\alpha_j(M_k)=6>0$ for $k\ne j$; hence $u_D=\infty$. A single inequality with coefficients of degree one, as in Section~\ref{sec:setting}, never suffices: for the kite $\theta_iG(\mathbf 1)=G(\mathbf 1)=64$ for every $i$, where $\mathbf 1=(1,\dots,1)$, so every admissible pair $(V,K)$ has $\sum_k\alpha_k(-V-K)=\sum_iQ_i(\mathbf 1)-K(\mathbf 1)=W(\mathbf 1)/G(\mathbf 1)\ge0$, and some atom survives. With quadratic coefficients one operator suffices: $M=\sum_jx_jM_j$ has $Mu=\sum_jx_jW_j/G^2\ge0$ and $\alpha_k(M)=-2$ for every $k$, and the proof of Proposition~\ref{prop:frame}(d) applies to it unchanged, with $\sigma\in\Sigma_{D-3}$ in (I).
\end{remark}

\begin{remark}[the double box]\label{rem:dbox}
The massless planar double box in $\mathsf d=6$ has seven lines and $u=U^{-2}F^{-1}$, so $G=U^2F$ is a form of degree $7=n$. It consists of two boxes that share a line. We take the Euclidean kinematic point at which the Mandelstam invariant of the channel whose cut crosses the shared line and the two lines parallel to it is $1$, and that of the other planar channel is $2$; the polynomials $U$, $F$ and the labeling of the lines are given in the ancillary file \texttt{dbox\_d6.txt}. In this labeling $x_0,x_4$ are the parameters of the two lines of one box that are adjacent to the shared line, and $x_1,x_3$ those of the other box. Let $\mathcal P_1$ be the set of tangent annihilators of order at most two with coefficients of degree at most two, of order three with coefficients of degree one, and of order one with coefficients of degree three. For every $P\in\mathcal P_1$ the restricted operator $P_T$ (defined as in Section~\ref{sec:kite}) on the edge $T=(0,4)$ maps $(x_0+x_4)^{-2}$, the density of the uniform measure, to zero, and likewise on the edge $(1,3)$; this is verified exactly for an integer basis of the annihilators in $\mathcal P_1$, given in \texttt{dbox\_p1.txt} (see the end of this section). Since $\vartheta=s(1-s)\,d/ds$ vanishes at the endpoints of the edge, the computation of Section~\ref{sec:cert} produces no boundary terms for this density, so the uniform measures on the edges $(0,4)$ and $(1,3)$ satisfy all relations of $\mathcal P_1$, and by Proposition~\ref{prop:frame}(a) $u_D=\infty$ for $\mathcal P_1$. An annihilator of order two with cubic coefficients has, on the edge $T=(0,4)$, the restricted operator $x_0x_4[(x_0+x_4)\theta_0+3x_0-x_4]$, which maps $(x_0+x_4)^{-2}$ to $x_0x_4(x_0-x_4)/(x_0+x_4)^2\ne0$. Its image under the exchange of the two boxes does the same on the edge $(1,3)$. Exact certificates in the sense of Section~\ref{sec:cert}, built from these two operators and $17$ operators of $\mathcal P_1$, exclude all $60$ strata of $Z$; the operators and certificates are in \texttt{dbox\_d6.txt}. Hence $\mathcal C(\mathcal P)=\{0\}$ for the set $\mathcal P$ of these 19 operators, and with them both bounds converge by Proposition~\ref{prop:frame}(c). Thus for the double box the obstruction seen with $\mathcal P_1$ is an artifact of the truncation, while for the kite it is present at all orders.
\end{remark}

\begin{remark}[boundary data]\label{rem:bdata}
Relations generated by operators that are not tangent need boundary data, such as the sub-sector integrals supplied in \cite{Zeng2023}, and at fixed dimension such data need not exist. Consider a first-order annihilator $\sum_ia_i\partial_i+a$ of $u$, with forms $a_i$ of one degree and a form $a$ of degree one less. It is a tangent operator exactly when each $a_i$ is divisible by $x_i$; otherwise IBP, with a form $p$ as test function, leaves on the face $\{x_i=0\}$ of $S$ a boundary term: the integral of $(a_i\,p\,u)|_{x_i=0}$ with respect to the measure $\lambda_i$, defined on the face as $\lambda$ is defined on $S$. For the kite at $\mathsf d=4$ the simplest integrals of this kind diverge: $\int x_j\,u|_{x_i=0}\,d\lambda_i=\infty$ for all $i\ne j$ (these are the Feynman integrals of the graph with line $i$ contracted and one propagator squared). Indeed, for $i\le3$ and $k=\tau(i)$ we have $F|_{x_i=0}=x_kF'$ and $U|_{x_i=0}=x_kU'+U''$ with nonzero forms $F',U',U''$ that do not contain $x_k$. So in a chart $x_l=1$ of the face, $l\ne i,k$, as a function of $x_k$ with the other variables fixed, $x_j\,u|_{x_i=0}$ is a constant times $1/(x_k(x_kU'+U''))$ if $j\ne k$, and a constant times $1/(x_kU'+U'')$ if $j=k$; its integral over $x_k\in(0,\infty)$ diverges logarithmically, at $0$ in the first case and at $\infty$ in the second. For $i=4$ the same holds in the chart $x_3=1$ for the variable $s=x_0+x_1$ at a fixed ratio $x_0/x_1$, with divergence at $0$ for $j\in\{2,3\}$ and at $\infty$ for $j\in\{0,1\}$: here $U|_{x_4=0}=s(x_2+x_3)$, $F|_{x_4=0}=x_0x_1(x_2+x_3)+s\,x_2x_3$ with $x_0x_1$ proportional to $s^2$, and $dx_0\,dx_1$ contributes a factor $s\,ds$. This does not show that the boundary terms of every non-tangent annihilator diverge, because $a_ip$ can vanish where $u|_{x_i=0}$ is singular: the operator $f\mapsto\partial_i(Gf)$ annihilates $u$, is not tangent, and has finite boundary terms since $Gu=1$, but its relations do not involve $u$ and are implied by (G). Whether non-tangent relations whose boundary terms are finite, or are regularized as in \cite{Zeng2023}, remove the atoms of the kite is left open.
\end{remark}

\begin{remark}[non-integer dimension]\label{rem:noninteger}
At $\mathsf d=19/5$ and $\mathsf d=21/5$ the obstruction disappears. Here $u=U^{5-3\mathsf d/2}F^{\mathsf d-5}$ is homogeneous of degree $-5$ but is not the reciprocal of a form, so the bootstrap of Section~\ref{sec:setting} does not apply as stated; but $u$ is integrable by the weighted form of the Newton-polytope criterion \cite{BerkeschForsgardPassare2014}, Lemmas~\ref{lem:ibp} and~\ref{lem:vertex} hold verbatim (their proofs use only that $u$ is integrable and smooth on the open simplex), and with $Z=S\cap\{UF=0\}$ exact certificates built from eleven annihilators of order at most three with coefficients of degree at most two (ancillary files \texttt{kite\_d19\_5.txt}, \texttt{kite\_d21\_5.txt}) exclude all $17$ strata of $Z$: no nonzero positive measure on $Z$ satisfies the tangent relations.
\end{remark}

\paragraph{Computer-assisted parts and ancillary files.} The inclusion $\subseteq$ in Theorem~\ref{thm:main}(d), statement (e), the statement about $\mathcal P_1$ and the certificates of Remark~\ref{rem:dbox}, and Remark~\ref{rem:noninteger} were verified with exact computer algebra. The ancillary files contain the operators and the certificates of Section~\ref{sec:cert} and of Remarks~\ref{rem:dbox} and~\ref{rem:noninteger}, a description of the format (\texttt{readme.txt}), and a script \texttt{verify.py} that uses only the Python standard library. The script checks, in exact rational arithmetic: that $U$, $F$ are the Symanzik polynomials of each graph; that $Pu=0$ for every operator, as an identity of rational functions; that every certificate uses monomials with $\supp(a)=T$ and restricts to the stated polynomial with coefficients of one sign on $T$, and that the certificates cover the claimed strata in the top-down order; the restrictions of $P_\ast$, $P_\ast^\tau$ and of the two double-box operators with cubic coefficients to their edges; the coefficients of the $W_j$ and the atom values in (e); and, for each class of operators that make up $\mathcal P_1$, that given integer annihilators form a basis of all annihilators in the class (a rank count, with nonsingular submatrices) and that their restrictions to the edges $(0,4)$, $(1,3)$ annihilate the uniform densities. The command \texttt{python3 verify.py} runs all $196$ checks in about a minute. All other statements are proved in the text.

\paragraph{Open question.} Find a criterion, in terms of the graph and of the exponents of $U$ and $F$, for a vertex $e_j\in Z$ to satisfy $\alpha_j(P)=0$ for all $P\in\mathcal A$, and, more generally, for $\mathcal C(\mathcal A)\neq\{0\}$.

\section*{Acknowledgments}
The computer checks were assisted by the AI tool Claude (Anthropic). The author takes full responsibility for the content.

\section*{Statements and Declarations}
\paragraph{Competing interests.} The author has no competing interests to declare.
\paragraph{Funding.} No funding was received for this work.
\paragraph{Data availability.} The operators, certificates and the verification script supporting the computer-assisted statements are available as ancillary files of arXiv:2612.25631.

\end{document}